\documentclass{article}
\usepackage{amsmath}
\usepackage{amssymb}
\usepackage{capt-of}
\usepackage{hyperref}
\usepackage{mathtools}
\usepackage{mathrsfs}
\usepackage{fancyhdr}
\usepackage{appendix}
\fancypagestyle{firstpage}{
\fancyhead[R]{
MIPT/TH-35/26\\
ITEP/TH-45/26\\
IITP/TH-38/26}

}
\usepackage{authblk}
\usepackage{hyperref}

\author[1]{Yaroslav Drachov\thanks{\href{mailto:drachov.yai@phystech.edu}{\texttt{drachov.yai@phystech.edu}}}}
\author[1,2,3,4]{Alexei Morozov\thanks{\href{mailto:morozov@itep.ru}{\texttt{morozov@itep.ru}}}}
\affil[1]{Moscow Institute of Physics and Technology, 141701 Dolgoprudny, Russia}
\affil[2]{NRC ``Kurchatov Institute'', 123182, Moscow, Russia}
\affil[3]{Institute for Theoretical and Experimental Physics, Moscow 117218, Russia}
\affil[4]{Institute for Information Transmission Problems, Moscow 127994, Russia}

\usepackage[subentry=true,maxalphanames=4, minalphanames=3,style=trad-alpha]{biblatex}

\usepackage{amsmath}
\usepackage{amssymb}

\date{}
\title{Itzykson-Zuber correlators: Ward identities and non-symmetric functions}
\hypersetup{
 pdfauthor={},
 pdftitle={Itzykson-Zuber correlators: Ward identities and non-symmetric functions},
 pdfkeywords={},
 pdfsubject={},
 pdfcreator={},
 pdflang={English}}
\begin{document}

\maketitle
\thispagestyle{firstpage}
\begin{abstract}
The character expansion of the Itzykson–Zuber (IZ) integral is a central tool in the modern theory of matrix models. While the integral itself is a symmetric function admitting an expansion in Schur polynomials, its correlators are generally non-symmetric functions, and the conventional character expansion is therefore no longer applicable in its original form. In this paper, we develop a description of IZ correlators in terms of non-symmetric functions. Remarkably, a single special function suffices to express all these correlators: the Dunkl kernel. The resulting expressions are linear in the Dunkl kernel and considerably simpler than their determinantal counterparts.
\end{abstract}
\section{Introduction}
\label{sec:context-and-motivation}

Our existing understanding of quantum field theory is based on the idea
that the functional integral has various saddle points,
and there are perturbative expansions around each of them, controlled
by the corresponding Feynman diagrams, and satisfying peculiar
Picard-Fuchs equations \cite{MMRS}.  In practice much is known about
non-perturbative sums in supersymmetric models where the perturbative part
is drastically simplified and can sometimes be entirely neglected.  On the
other hand, we know a lot about perturbative expansion, its properties
and even summation techniques (Borel transform and resurgence
\cite{Marino,MirMor}) -- in the special case of Gaussian theories, like
free-field representations \cite{GMMOS} and matrix models \cite{UFN3}.
Remarkably, both these directions are controlled by
integrability theory \cite{GKMMM}.  This, however, may not constitute entirely
convincing evidence, because all the models (supersymmetric, free
fields, matrix models, perturbation theory around the Gaussian point)
are, in fact, exactly solvable.  The precise meaning of this term evolves
with time, and it is still a question to what extent {\it quantum}
correlators can deviate from solvability -- be truly {\it chaotic}.
The main research direction here is to eliminate specific properties
of the models studied so far.  In particular, of great importance is
the study of the next step -- towards apparent non-Gaussianity.

It has long been known that such an opportunity is provided by unitary
integrals -- which are essentially non-Gaussian yet exactly solvable,
so one can test and develop intuition by studying them.
Unsurprisingly, however, this is not such a simple task, and research
in this field does not attract so much attention.  In this paper we
revisit the old problem of unitary correlators in the first
non-trivial Itzykson-Zuber model \cite{IZC, MOR92a, Eyn04a,
  EF06,Mor10, MO24, MS25, MS26, MS26a}, and emphasize one special
feature of the emerging description: it is entirely based on a
fundamental quantity in the realm of non-symmetric functions --- the Dunkl
kernel $K(\mathbf x,\mathbf y)$ \cite{Dun91}, which defines both the
partition function and pair correlators.  It also defines all other
correlators, which depend on $K(\mathbf x,\mathbf y)$ {\it linearly},
although the resulting expressions are more involved than those for pair correlators.  $K(\mathbf x,\mathbf y)$ has
various descriptions: it reorganizes the exponential saddle-point
contributions to the IZ integral, which are essentially non-perturbative in nature. The partition function is its full symmetrization,
whereas pair correlators are partial symmetrizations obtained by
restricting the permutation sum.  $K(\mathbf x,\mathbf y)$ is a unique
analytic solution of simple equations, introduced by Charles F. Dunkl.
It consists of a non-perturbative exponential part, a singular factor,
reminiscent of free-field correlators, and some numerators --
deserving better understanding.  As already mentioned, multi-point
correlators in non-Gaussian theory do not satisfy Wick's theorem --
instead all these correlators are made {\it linearly} from just one
$K$.  $K(\mathbf x,\mathbf y)$ also admits a character expansion -- in
non-symmetric polynomials -- which can be summed into non-perturbative
exponentials.  This paper is just the first step towards understanding
the full powers of $K(\mathbf x,\mathbf y)$ in this and many other
contexts, and perhaps, building the prototype of the central object in
the future theory of non-Gaussian models.

The Itzykson-Zuber integral \autocite{Har57,IZ80} naturally appears in the realm of matrix models whenever one has more than one matrix in the integral and the simplest coupling between two matrices of the form \( \operatorname{tr} XY \). For instance, it is more or less unavoidable in the context of matrix chains \cite{IZ80} and Kontsevich-like models \cite{Kon92,MMM92,MMS96}. The Itzykson-Zuber measure is also a key building block in the Kazakov-Migdal model \cite{KM93} of lattice gluodynamics. The IZ integral is defined as
\begin{equation}
I = \int_{U(N)} e^{\operatorname{tr} ( X U Y U^{\dagger} )} dU,
\end{equation}
where \( X,\, Y\) are Hermitian matrices, and \( dU \) is Haar measure on \( U(N) \) satisfying \( d(VUW) = dU \) for unitary \( V \) and \( W \). The measure is normalized by \( \int_{U(N)}dU = 1 \). Due to this invariance \( I \) depends only on the eigenvalues of \( X \) and \( Y \): \( I = I(\mathbf{x},\mathbf{y}) \). Thanks to the same invariance \( I \) is a symmetric function in both \( \mathbf{x} \) and \( \mathbf{y} \). Itzykson-Zuber integral is an eigenfunction of the Calogero-Moser Hamiltonian
\begin{equation}
\left[ \sum_{i = 1}^N \frac{\partial^2 }{\partial x_i^2} + \sum_{j \ne i}^{} \frac{1}{x_i - x_j} \left( \frac{\partial }{\partial x_i}  - \frac{\partial }{\partial x_j}  \right) \right]I(\mathbf{x},\mathbf{y}) = \sum_{i = 1}^{N}y_i^2 I(\mathbf{x},\mathbf{y})
\end{equation}
which can be written in terms of Dunkl operators
\begin{equation}
D_i = \frac{\partial }{\partial x_i} + \sum_{j \ne i}^{} \frac{1 - s_{ij}}{x_i - x_j}
\end{equation}
(\( s_{ij} \) interchanges \( x_i \) and \( x_j \)) as
\begin{equation}
\sum_{i = 1}^{N}D_i^2 I = \sum_{i = 1}^{N}y_i^2 I.
\end{equation}
The same is true for all the higher-order Calogero-Moser Hamiltonians
\begin{equation}
\sum_{i = 1}^{N}D_i^n I = \sum_{i = 1}^{N}y_i^n I, \qquad n = 1, \dots, N.
\end{equation}
The IZ integral can even be defined as an analytic solution of this system on the space of symmetric functions with the normalization condition \( I(\mathbf{0},\mathbf{y}) = 1 \).

At this stage it is quite tempting to relax the restriction to symmetric functions and solve instead the system
\begin{equation}
D_i K(\mathbf{x},\mathbf{y}) = y_i K(\mathbf{x},\mathbf{y}), \qquad i = 1, \dots, N,
\end{equation}
with the normalization condition \( K(\mathbf{0},\mathbf{y}) = 1 \). The analytic solution of this system is no longer symmetric, though it is unique and is known as the Dunkl kernel \cite{Dun91}. The IZ integral is expressed in terms of Dunkl kernels as \cite{Opd93}
\begin{equation}
I(\mathbf{x},\mathbf{y}) =\frac{1}{N!} \sum_{\sigma \in S_N}^{}K(\mathbf{x}, \sigma \mathbf{y}).
\end{equation}
Nothing of the above is needed to compute the IZ integral itself, or its various expansions. \emph{Character expansion} of \cite{IZ80}
\begin{equation}
I(\mathbf{x},\mathbf{y}) = \sum_{\lambda:\ell(\lambda)\le N}^{} \frac{s_{\lambda}(\boldsymbol{\rho})}{s_{\lambda}(1^N)}s_{\lambda}(\mathbf{x})s_{\lambda}(\mathbf{y})
\end{equation}
is possible here due to the symmetry of \( I(\mathbf{x},\mathbf{y}) \), since it is an expansion in symmetric Schur polynomials. In the expression above \( \lambda \) are partitions, \( s_{\lambda} \) are Schur polynomials and specialization \(\boldsymbol{\rho}\) is such that \(\sum_{i}^{}\rho_i^k = \delta_{k,1}\).

But in the problem of computing correlators with respect to the Itzykson-Zuber measure
\begin{equation}
\left\langle  \cdots \right\rangle = \int_{U(N)} \cdots e^{\operatorname{tr} ( X U Y U^{\dagger} )} dU
\end{equation}
one sees immediately that these are no longer symmetric functions (take, for example \( \left\langle |U_{ij}|^2 \right\rangle \))! Thus the technique of character expansion is no longer applicable here in its original form. Fortunately, Dunkl kernels also have their analogue of character expansion \cite{BF98}
\begin{equation}
K(\mathbf x,\mathbf y)
=
\sum_{\eta\in\mathbb N^N}
\frac{E_\eta(\mathbf x)E_\eta(\mathbf y)}{(E_{\eta}, E_{\eta})}.
\end{equation}
The expansion is now over non-symmetric Schur polynomials \( E_{\eta} \)  \cite{Opd95} (more on them in Section \ref{sec:nssp}). The Dunkl pairing \( (\cdot,\cdot) \) above for the homogeneous \(p\) and \(q\) of the same degree is defined as
\begin{equation}
(p,q) = p(\mathbf{D})q(\mathbf{x}),
\end{equation}
where \(\mathbf{D}\) is a vector of Dunkl operators.

These are the reasons why the language of Dunkl kernels is very natural for the problem of computing IZ correlators and their ``character expansions''. One of the results of the present paper is explicit expressions for all the non-zero correlators up to the fourth order
\begin{itemize}
\item two-point
  \begin{equation}
    \label{eq:c1}
\left\langle |U_{ij}|^2 \right\rangle = \frac{1}{N!}\sum_{\sigma: \sigma(i) = j}^{} K( \mathbf{x}, \sigma\mathbf{y}).
\end{equation}
\item four-point (using shorthand \(K_{\sigma} = K(\mathbf{x}, \sigma \mathbf{y})\))
\begin{itemize}
\item Distinct rows and columns: \(i \ne k\), \(j \ne l\)
  \begin{align}
    \label{eq:c2}
\left\langle U_{ij}U_{kl}
\overline{U_{il}}\overline{U_{kj}}\right\rangle
&=\frac1{N!}
\sum_{\substack{\sigma(i)=j\\\sigma(k)=l}}
\frac{K_{\sigma(ik)}-K_\sigma}
{(x_i-x_k)(y_j-y_l)},\\
\left\langle |U_{ij}|^2|U_{kl}|^2\right\rangle
&=\frac1{N!}
\sum_{\substack{\sigma(i)=j\\\sigma(k)=l}}
\left[
K_\sigma+
\frac{K_{\sigma(ik)}-K_\sigma}
{(x_i-x_k)(y_j-y_l)}
\right].
\end{align}
\item Same row: \(i = k\), \(j \ne l\)
  \begin{equation}
    \label{eq:c3}
\left\langle |U_{ij}|^2|U_{il}|^2\right\rangle
=\frac1{N!}\sum_{\sigma(i)=j}
\frac{
K_\sigma-K_{(jl)\sigma}
}{
(x_i-x_{\sigma^{-1}(l)})(y_j-y_l)
}.
\end{equation}
\item Same column: \(i \ne k\), \(j = l\)
  \begin{equation}
    \label{eq:c4}
\left\langle |U_{ij}|^2|U_{kj}|^2\right\rangle
=\frac1{N!}\sum_{\sigma(i)=j}
\frac{
K_\sigma-K_{\sigma(ik)}
}{
(x_i-x_k)(y_j-y_{\sigma(k)})
}.
\end{equation}
\item Same entry: \(i = k\), \(j = l\)
  \begin{equation}
    \label{eq:cn}
\left\langle |U_{ij}|^4\right\rangle
=\frac1{N!}\sum_{\sigma(i)=j}
\left[
K_\sigma-
\sum_{k\ne i}
\frac{
K_\sigma-K_{\sigma(ik)}
}{
(x_i-x_k)(y_j-y_{\sigma(k)})
}
\right].
\end{equation}
\end{itemize}
\end{itemize}
Accompanied by the explicit expression for the Dunkl kernel we derive in Section \ref{sec:dunkl-kernel-explicit-expression}
\begin{equation}
K(\mathbf{x},\mathbf{y})= \frac{\prod_{k=1}^{N}k!}{\Delta(\mathbf{y})^2}
\prod_{i<j}(D_i-y_j)
\frac{\det[e^{x_i y_j}]}{\Delta(\mathbf{x})}
\end{equation}
these provide a simple, algorithmic method of computing such IZ correlators for all \( N \). Vandermonde determinant above is
\begin{equation}
\Delta(\mathbf x)=\prod_{i<j}(x_i-x_j).
\end{equation}
Several remarks are in order concerning expressions for correlators above. It is quite unexpected that we have obtained expressions \emph{linear} in \( K \). The only intuition one might have about the structure of higher-order correlators comes from the Gaussian case and its various modifications. Gaussian \( 2n \)-point correlators, in contrast, are constructed using products of \( n \) pair ones --- \emph{non-linear} in propagators.

The research program of obtaining character expansion-like formulae for IZ correlators was initiated in \cite{Mor10}, and further developed in \cite{MO24,MS25,MS26,MS26a}. The present paper continues this line of research. But one should keep in mind that this is only half of the story: starting with determinantal formula of Harish-Chandra \cite{Har57} for the Itzykson-Zuber integral
\begin{equation}
I = \left(\prod_{k=1}^{N-1}k!\right)
\frac{\det_{1\le i,j\le N}(e^{x_i y_j})}
{\Delta(\mathbf x)\Delta(\mathbf y)},
\end{equation}
and one for pair IZ correlator \cite{MOR92a,Eyn04a}, the determinantal formula for all IZ correlators was established in \cite{EF06}. The two- and four-point calculations using these formulae are presented in Appendix \ref{sec:dffc}.

The determinantal formula of \cite{EF06} was obtained using Wick's theorem for the Gaussian ensemble on the positive Borel subalgebra of \( \mathfrak{u}(N)_{\mathbb{C}} \) --- strictly upper triangular matrices. Thus, the calculation of the pre-exponential factors is actually Gaussian (modulo taking residues in order to obtain individual correlators). Non-perturbative exponentials though make the correlators as a whole essentially non-Gaussian, so even the logic of Wick's theorem disappears and we get expressions linear in \( K \).

In the present paper we formulate a procedure for obtaining all higher-order correlators in terms of Dunkl kernels. Section  \ref{sec:dunkl-kernel-explicit-expression} introduces Dunkl kernels. The procedure consists in utilizing antisymmetrization identity (proved in Section \ref{sec:antisymmetrization-identity}) together with Ward identities (proved in Section \ref{sec:ward-identities}) on generating functions of IZ correlators. In Section \ref{sec:four-point}, we apply the developed technique to derive all the four-point correlators listed above. We conclude with Section \ref{sec:c}, discussing the possible directions of future research along the way. Appendix \ref{sec:dffc} contains the well-known determinantal formulae of Itzykson-Zuber correlators, so they can be compared to the presented results.

\section{Calculus of Dunkl kernels}
\label{sec:dunkl-kernel-explicit-expression}
In this section, we discuss the computation of Dunkl kernels, their key properties, and their use in expressing correlators.

\subsection{Explicit expression for Dunkl kernel}
This part is very much inspired by the reconstruction formula for pair correlator of \cite{BE09}. Let us consider multivariate Lagrange polynomials
\begin{equation}
P(\mathbf{z})=\prod_{i<j}\frac{z_i-y_j}{y_i-y_j}.
\end{equation}
They possess the following remarkable property
\begin{equation}
P(\sigma \mathbf{y})=
\begin{cases}
1,&\sigma=\mathrm{id},\\
0,&\sigma\ne\mathrm{id},
\end{cases}
\end{equation}
This is due to every nonidentity permutation having at least one \(i\) such that \(\sigma(i)>i\). Taking \(j=\sigma(i)\), the corresponding numerator vanishes:
\[
y_{\sigma(i)}-y_j=0.
\]
Since the Dunkl operators commute, we can substitute \(z_i=D_i\). By the eigenfunction property,
\begin{equation}
P(\mathbf{D})K(\mathbf{x},\sigma \mathbf{y})
=P(\sigma \mathbf{y})K(\mathbf{x},\sigma \mathbf{y}).
\end{equation}
Consequently,
\begin{equation}
\begin{aligned}
P(\mathbf{D})I(\mathbf{x},\mathbf{y})
&=\frac1{N!}\sum_{\sigma\in S_N}
P(\sigma \mathbf{y})K(\mathbf{x},\sigma \mathbf{y})\\
&=\frac1{N!}K(\mathbf{x},\mathbf{y}).
\end{aligned}
\end{equation}
Thus
\begin{equation}
  \label{eq:kexp}
\begin{split}
K(\mathbf{x},\mathbf{y})&=N!\prod_{i<j}
\frac{D_i-y_j}{y_i-y_j}I(\mathbf{x},\mathbf{y})\\
&= \boxed{\frac{\prod_{k=1}^{N}k!}{\Delta(\mathbf{y})^2}
\prod_{i<j}(D_i-y_j)
\frac{\det[e^{x_i y_j}]}{\Delta(\mathbf{x})}.}
\end{split}
\end{equation}
Define \(x_{ij} = x_i - x_j\), \(y_{ij} = y_i - y_j\). For the first few values of  \(N\) we have
\begin{itemize}
\item \(N = 1\)
\begin{equation}
K(x_1,y_1)=e^{x_1y_1}
\end{equation}
\item \(N = 2\)
\begin{equation}
K(\mathbf x,\mathbf y)
=
\frac{2}{x_{12}^{2}y_{12}^{2}}
\left[
(x_{12}y_{12}-1)e^{x_1y_1+x_2y_2}
+e^{x_1y_2+x_2y_1}
\right]
\end{equation}
\item \(N = 3\)
\begin{equation}
\begin{aligned}
K(\mathbf x,\mathbf y)
={}&
\frac{12}{
x_{12}^{2}x_{13}^{2}x_{23}^{2}
y_{12}^{2}y_{13}^{2}y_{23}^{2}}
\Bigl\{
\\
&\left[
(x_{12}y_{12}-1)(x_{13}y_{13}-1)(x_{23}y_{23}-1)-1
\right]
e^{x_1y_1+x_2y_2+x_3y_3}
\\
&+
\left[
(x_{12}y_{12}-1)(x_{13}y_{13}-1)+x_{23}y_{23}+1
\right]
e^{x_1y_1+x_2y_3+x_3y_2}
\\
&+
\left[
(x_{13}y_{13}-1)(x_{23}y_{23}-1)+x_{12}y_{12}+1
\right]
e^{x_1y_2+x_2y_1+x_3y_3}
\\
&+
\left[x_{12}y_{23}-x_{23}y_{12}-2\right]
e^{x_1y_2+x_2y_3+x_3y_1}
\\
&+
\left[x_{23}y_{12}-x_{12}y_{23}-2\right]
e^{x_1y_3+x_2y_1+x_3y_2}
\\
&+
\left[
x_{12}x_{23}y_{12}y_{23}+x_{23}y_{12}+x_{12}y_{23}+2
\right]
e^{x_1y_3+x_2y_2+x_3y_1}
\Bigr\}
\end{aligned}
\end{equation}
\end{itemize}
\subsection{Correlators in terms of Dunkl kernels}
\label{subsec:ctdk}
The recipe for obtaining (\ref{eq:c1})-(\ref{eq:cn}) and all higher-order expressions is as follows. First, by left and right diagonal-unitary invariance, all potentially nonzero matrix-element correlators can be written in the form
\begin{equation}
  \label{eq:c}
C^{\sigma}_{\mathbf{i}\mathbf{j}}(\mathbf{x},\mathbf{y}) = \left\langle \prod_{k = 1}^n U_{i_k j_k}\overline{U_{i_k j_{\sigma(k)}}} \right\rangle, \qquad \sigma \in S_n.
\end{equation}
We proceed by defining the following generating functions of all \( 2n \)-point correlators
\begin{equation}
W_{\sigma}(\mathbf{u},\mathbf{v})=\left<  \prod_{c \in \operatorname{cycles}(\sigma)}^{} \operatorname{tr} \left( \prod_{i \in c}^{} \frac{1}{u_i - X}U \frac{1}{v_i - Y}U^{-1} \right)    \right>,
\end{equation}
where \(\sigma \in S_n\), the product within each cycle is taken in reverse cyclic order, i.e. for \(c = (a_1 \dots a_n)\) one has
\begin{equation}
\prod_{a \in c} M_a = M_{a_n} \cdots M_{a_1}.
\end{equation}
The use of such generating functions goes back to \cite{EF06}. The individual correlators are extracted from these functions as
\begin{equation}
C_{\mathbf{i}\mathbf{j}}^{\sigma} =\left(  \prod_{k = 1}^{n}\underset{\substack{u_k=x_{i_k}\\v_k=y_{j_k}}}
{\operatorname{Res}} \right)
 W_\sigma(\mathbf u,\mathbf v).
\end{equation}
\(W_{\sigma}\), in turn, are obtained using
\begin{itemize}
\item Antisymmetrization identity (proved in Section \ref{sec:antisymmetrization-identity})
  \begin{equation}
    \label{eq:ai}
\sum_{\sigma \in S_n}^{}\operatorname{sgn}(\sigma) W_{\sigma} = \frac{1}{N!}\sum_{\sigma \in S_N}^{}K_{\sigma} \sum_{i_1, \dots, i_n \in [N]\atop \text{pairwise distinct}}
\displaystyle \prod_{k=1}^n\frac{
\displaystyle  1
}{
(u_k-x_{i_k})(v_k-y_{\sigma(i_k)})}.
\end{equation}
\item Ward identities (proved in Section \ref{sec:ward-identities})
  \begin{multline}
    \label{eq:wii}
(v_{\sigma(a)} - v_a) W_{\sigma} = \sum_{b \ne a}^{} \frac{1 - s_{ab}}{u_a - u_b} W_{\sigma(ab)}   - \frac{(1 - s_{a\sigma^{-1}(a)})W_{\sigma\setminus a}}{u_a - u_{\sigma^{-1}(a)}}\\
- \frac{(1 - s_{a\sigma(a)}) W_{\sigma\setminus\sigma(a)}}{u_a - u_{\sigma(a)}},
\end{multline}
where \(s_{ab}\) now permutes \(u_a\) and \(u_b\).
\end{itemize}
For instance, in the two-point case, the antisymmetrization identity is enough to determine the only generating function \(W_{(1)}\)
\begin{equation}
  \label{eq:w1uv}
W_{(1)}(u,v) = \frac{1}{N!}\sum_{\sigma \in S_N}^{}K_{\sigma} \sum_{i = 1}^N
\displaystyle\frac{
\displaystyle  1
}{
(u-x_{i})(v-y_{\sigma(i)})}.
\end{equation}
The individual correlators are then given by
\begin{equation}
  \label{eq:uij2}
\begin{split}
\left\langle |U_{ij}|^2 \right\rangle &= \operatorname*{Res}_{\substack{u = x_i \\
v = y_j}} W_{(1)}(u,v) \\
&= \frac{1}{N!}\sum_{\sigma \in S_N}^{}K_{\sigma} \delta_{j\sigma(i)}\\
&= \frac{1}{N!}\sum_{\sigma: \sigma(i) = j}^{} K_{\sigma}
\end{split}
\end{equation}
as expected.

In the four-point case antisymmetrization identity
\begin{equation}
\mathscr{A} = W_{(1)(2)} - W_{(12)} = \frac{1}{N!} \sum_{\sigma}^{}K_{\sigma} \sum_{i \ne j}^{}\frac{1}{(u_1 - x_i)(v_1 - y_{\sigma(i)})(u_2 - x_j)(v_2 - y_{\sigma(j)})}
\end{equation}
should be accompanied by corresponding Ward identities
\begin{align}
  \label{eq:wi4}
(v_2 - v_1) W_{(12)} &= \frac{1 - s_{12}}{u_1 - u_2}(W_{(1)(2)}- W_{(1)} - W_{(2)}),\\
0 &= \frac{1 - s_{12}}{u_1 - u_2}W_{(12)},
\end{align}
where \(W_{(i)} = W_{(1)}(u_i, v_i)\). We have
\begin{equation}
  \label{eq:w12}
W_{(12)} = \frac{1 - s_{12}}{(v_2 - v_1)(u_1 - u_2)}(\mathscr A - W_{(1)} - W_{(2)}),
\end{equation}
and
\begin{equation}
  \label{eq:w122}
W_{(1)(2)} = \mathscr A + W_{(12)}.
\end{equation}
The prescribed residues of these expressions now give all the four-point correlators listed in Section \ref{sec:context-and-motivation} (see Section \ref{sec:four-point} for technical details and examples).

The resulting expressions should be compared with determinantal formulae for IZ correlators. For example, in the case of pair correlator one has \cite{MOR92a,Eyn04a}
\begin{equation}
  \label{eq:pc}
C^{(1)}_{ij} = \left\langle |U_{ij}|^2 \right\rangle = \frac{(-1)^{i+j}e^{x_i y_j}\displaystyle\prod_{k=1}^{N-1}k!}
{\Delta(\mathbf x)\Delta(\mathbf y)}
\det_{\substack{k\ne i\\l\ne j}}
\left[
e^{x_k y_l}
-
\frac{
e^{x_k y_l}-e^{x_k y_j+x_i y_l-x_i y_j}
}{
(x_i-x_k)(y_j-y_l)
}
\right].
\end{equation}
The formulae of Eynard and Prats Ferrer \autocite{EF06} for higher correlators are also described in Appendix \ref{sec:dffc} using four-point correlators as an example. One of the main advantages of our suggested approach is that formulae for individual higher-order correlators are much simpler than those coming from the determinantal ones. The price paid for this simplicity is introduction of special functions --- Dunkl kernels, natural for this problem.
\subsection{Restricted permutation sums}
The relationship between
\begin{equation}
\left\langle 1 \right\rangle = \frac{1}{N!} \sum_{\sigma \in S_N}^{}K(\mathbf{x}, \sigma \mathbf{y})
\end{equation}
and
\begin{equation}
\left\langle |U_{ij}|^2 \right\rangle = \frac{1}{N!} \sum_{\sigma: \sigma(i) = j}^{}K(\mathbf{x},\sigma \mathbf{y})
\end{equation}
is remarkably simple and deserves special attention. The former expression is completely symmetrized in \( \mathbf{x} \) and \( \mathbf{y} \). For example, in the \( N = 2 \) case
\begin{equation}
\begin{split}
\left\langle 1 \right\rangle &= \frac12\left[
K(\mathbf x,(y_1,y_2))
+K(\mathbf x,(y_2,y_1))
                   \right]\\
                 &=
                 \begin{multlined}[t]
\frac{1}{x_{12}^{2}y_{12}^{2}}
\Big[
(x_{12}y_{12}-1)e^{x_1y_1+x_2y_2}
+e^{x_1y_2+x_2y_1}\\
+(-x_{12}y_{12}-1)e^{x_1y_2+x_2y_1}
+e^{x_1y_1+x_2y_2}\Big]\end{multlined}\\
                 &= \frac{e^{x_1y_1+x_2y_2}-e^{x_1y_2+x_2y_1}}
{x_{12}y_{12}}.
\end{split}
\end{equation}
The pair correlator, on the contrary, is only partially symmetrized
\begin{equation}
\begin{aligned}
\left\langle |U_{11}|^2\right\rangle
=\left\langle |U_{22}|^2\right\rangle
&=\frac12K(\mathbf x,(y_1,y_2))\\
&=\frac{
(x_{12}y_{12}-1)e^{x_1y_1+x_2y_2}
+e^{x_1y_2+x_2y_1}
}{x_{12}^2y_{12}^2},
\\[6pt]
\left\langle |U_{12}|^2\right\rangle
=\left\langle |U_{21}|^2\right\rangle
&=\frac12K(\mathbf x,(y_2,y_1))\\
&=\frac{
e^{x_1y_1+x_2y_2}
-(x_{12}y_{12}+1)e^{x_1y_2+x_2y_1}
}{x_{12}^2y_{12}^2}.
\end{aligned}
\end{equation}
This seemingly innocuous restriction of the permutation sum takes us beyond the familiar framework of symmetric functions, in which character expansions and many other results have been established, and, at the same moment, reveals the richer structure of non-symmetric functions.

Further restriction of the sum allows calculating only a very special subset of correlators (\(i_1, \dots, i_n\) and \(j_1, \dots, j_n\) are pairwise distinct)
\begin{equation}
\left\langle \left( \prod_{k = 1}^{n} U_{i_kj_k} \right) \overline{\det(U_{i_m j_k})} \right\rangle = \frac{1}{N!} \sum_{\sigma \in S_N \atop \sigma(i_k) = j_k \forall k}^{}K_{\sigma}
\end{equation}
(see Section \ref{sec:antisymmetrization-identity}), while all the others are obtained from these using Ward identities. Additional fractions appear in their expressions for precisely this reason, since they are the building block of any formulation of Ward identities.

\subsection{Characters-like expansion of the Dunkl kernel}
\label{sec:nssp}
As briefly mentioned in Section \ref{sec:context-and-motivation} the Dunkl kernel possesses the following expansion in non-symmetric Schur polynomials
\begin{equation}
  \label{eq:ke}
K(\mathbf x,\mathbf y)
=
\sum_{\eta\in\mathbb N^N}
\frac{E_\eta(\mathbf x)E_\eta(\mathbf y)}{(E_{\eta}, E_{\eta})}.
\end{equation}
In what follows we explain how non-symmetric Schur polynomials are defined and computed.

Non-symmetric Schur polynomials \cite{Opd95,KS97} are the monic simultaneous eigenpolynomials of the Cherednik operators
\begin{equation}
\xi_i = x_i D_i + \sum_{j > i}^{}s_{ij} - (N -1).
\end{equation}
For a composition \( \eta = (\eta_1, \dots, \eta_N) \), define
\begin{equation}
\bar\eta_i
=\eta_i-\#\{j<i:\eta_j\geq\eta_i\}
          -\#\{j>i:\eta_j>\eta_i\}.
\end{equation}
Then \( E_{\eta}(\mathbf{x}) \) is the unique homogeneous polynomial of degree \( |\eta| \) satisfying
\begin{equation}
\xi_i E_\eta=\bar\eta_i E_\eta\quad (i=1,\ldots,N),
\qquad [x^\eta]E_\eta=1.
\end{equation}
They can be constructed using Knop-Sahi recursion \cite{KS97,Sah96}. One starts from \( E_{(0, \dots, 0)} = 1 \) and proceeds with two moves:
\begin{itemize}
\item cyclic raising move
  \begin{equation}
  E_{\phi\eta}= \Phi E_{\eta},
  \end{equation}
\item adjacent swap
  \begin{equation}
  E_{s_i\eta}
  =\left(s_i-\frac{1}{\bar\eta_i-\bar\eta_{i+1}}\right)E_\eta
  \quad(\eta_i<\eta_{i+1}),
  \end{equation}
\end{itemize}
where the composition move is
\begin{equation}
\phi\eta=(\eta_2,\ldots,\eta_N,\eta_1+1),
\end{equation}
the cyclic raising operator is
\begin{equation}
(\Phi f)(x_1,\ldots,x_N)
=x_N f(x_N,x_1,\ldots,x_{N-1}),
\end{equation}
and \(s_i\) interchanges positions \(i,i+1\) in a composition, and variables \(x_i,x_{i+1}\) in a polynomial.

For instance, in the \( N = 2 \) case one has for \( \eta = (a,b) \) with \( a<b \),
\begin{equation}
\bar\eta_1=a-1,\qquad \bar\eta_2=b.
\end{equation}
Consequently the rules become
\begin{equation}
E_{(b,a)}=\left(s+\frac{1}{b-a+1}\right)E_{(a,b)},
\qquad
E_{(b,a+1)}=x_2E_{(a,b)}(x_2,x_1).
\end{equation}
For example, the composition path
\begin{equation}
(0,0)\xrightarrow{\phi}(0,1)
\xrightarrow{s}(1,0)
\xrightarrow{\phi}(0,2)
\xrightarrow{s}(2,0)
\end{equation}
produces
\begin{equation}
1
\longmapsto x_2
\longmapsto x_1+\tfrac12x_2
\longmapsto x_2^2+\tfrac12x_1x_2
\longmapsto x_1^2+\tfrac23x_1x_2+\tfrac13x_2^2,
\end{equation}
so we have
\begin{equation}
\begin{array}{c|l}
\eta & E_\eta(x_1,x_2)\\ \hline
(0,0)&1\\
(1,0)&x_1+\frac12x_2\\
(0,1)&x_2\\[2pt]
(2,0)&x_1^2+\frac23x_1x_2+\frac13x_2^2\\
(0,2)&x_2^2+\frac12x_1x_2
\end{array}
\end{equation}
In the same fashion all other non-symmetric Schur polynomials can be obtained.

In the notation of \cite{MMP26a} these are exactly the following Schur limit \( q=t=e^\varepsilon,\, \varepsilon\to0, \) from the untwisted (\( a = 1 \)) non-symmetric Macdonald polynomials.
\section{Antisymmetrization identity}
\label{sec:antisymmetrization-identity}
This section is devoted to the proof of (\ref{eq:ai}) together with several auxiliary identities. In the two-point case this identity alone is enough to find the correlator expression in terms of Dunkl kernels. For higher-order correlators, it must be supplemented by Ward identities, described in the next section.

Recall that
\begin{equation}
\left\langle 1 \right\rangle = \frac{1}{N!} \sum_{\sigma \in S_N}^{} K(\mathbf{x}, \sigma \mathbf{y}).
\end{equation}
On the other hand, the determinant expansion gives the pointwise identity
\begin{equation}
1 = \frac{\det U}{\det U} = \sum_{\sigma \in S_N}^{}\operatorname{sgn}(\sigma) \frac{\prod_{i = 1}^N U_{i\sigma(i)}}{\det U}.
\end{equation}
Taking the HCIZ average,
\begin{equation}
\left\langle 1 \right\rangle = \sum_{\sigma \in S_N}^{}\operatorname{sgn}(\sigma) \left\langle \frac{\prod_{i = 1}^{N} U_{i\sigma(i)}}{\det U} \right\rangle.
\end{equation}
Comparing these two decompositions of the partition function naturally suggests the conjecture
\begin{equation}
\boxed{K(\mathbf{x}, \sigma \mathbf{y}) = N! \operatorname{sgn}(\sigma) \left\langle \frac{\prod_{i = 1}^{N} U_{i\sigma(i)}}{\det U} \right\rangle.}
\end{equation}
In what follows we prove that this is indeed the case. Define
\begin{equation}
f_{\sigma}(U) = \frac{\operatorname{sgn}(\sigma)}{\det U} \prod_{i =1}^{N} U_{i \sigma(i)}.
\end{equation}
Let us start with the auxiliary identity \((U Y U^{-1}) U = U Y\). Taking the \((i,\sigma(i))\) matrix element gives
\begin{equation}
\sum_{j = 1}^{N}(UYU^{-1})_{ij} U_{j\sigma(i)} = y_{\sigma(i)}U_{i \sigma(i)}.
\end{equation}
Separating the diagonal term,
\begin{equation}
(UYU^{-1})_{ii} U_{i \sigma(i)} = y_{\sigma(i)}U_{i\sigma(i)} - \sum_{j \ne i}^{}(UYU^{-1})_{ij} U_{j\sigma(i)}.
\end{equation}
Multiplying by the remaining factors in \(f_{\sigma}\), we obtain
\begin{equation}
(UYU^{-1})_{ii}f_{\sigma} = y_{\sigma(i)} f_{\sigma} - \sum_{j \ne i}^{}(UYU^{-1})_{ij} U_{j\sigma(i)} \frac{\operatorname{sgn}(\sigma)}{\det U} \prod_{k \ne i}^{N} U_{k \sigma(k)}.
\end{equation}
This identity allows us to evaluate
\begin{equation}
\begin{split}
\frac{\partial }{\partial x_i} \left\langle f_{\sigma} \right\rangle &= \left\langle (UYU^{-1})_{ii} f_{\sigma}\right\rangle \\
& = y_{\sigma(i)}\left\langle f_{\sigma} \right\rangle - \sum_{j \ne i}^{} \left\langle (UYU^{-1})_{ij} U_{j\sigma(i)} \frac{\operatorname{sgn}(\sigma)}{\det U} \prod_{k \ne i}^{N} U_{k \sigma(k)} \right\rangle\\
&= y_{\sigma(i)}\left\langle f_{\sigma} \right\rangle - \sum_{j \ne i}^{} \frac{1}{x_i - x_j}\left\langle \left( U\frac{\partial }{\partial U}  \right)_{ij} U_{j\sigma(i)} \frac{\operatorname{sgn}(\sigma)}{\det U} \prod_{k \ne i}^{N} U_{k \sigma(k)} \right\rangle.
\end{split}
\end{equation}
Taking into account that
\begin{equation}
\left( U \frac{\partial }{\partial U}  \right)_{ij} \det U= \delta_{ij}\det U = 0 ,\qquad i \ne j,
\end{equation}
and (\ref{eq:uduu}), only two factors in row \(j\) contribute to the differentiation
\begin{equation}
\begin{split}
\MoveEqLeft\left( U \frac{\partial }{\partial U}  \right)_{ij} U_{j\sigma(i)} U_{j \sigma(j)} \frac{\operatorname{sgn}(\sigma)}{\det U} \prod_{k \ne i,j}^{N} U_{k \sigma(k)}\\
&= \frac{\operatorname{sgn}(\sigma)}{\det U} \left( U_{i\sigma(i)} U_{j \sigma(j)} + U_{j \sigma(i)}U_{i\sigma(j)} \right)\prod_{k \ne i,j}^{N} U_{k \sigma(k)}.
\end{split}
\end{equation}
The first term is precisely \(f_{\sigma}\). The second term corresponds to exchanging \(\sigma(i)\) and \(\sigma(j)\). Since
\begin{equation}
\operatorname{sgn}(\sigma(ij)) = - \operatorname{sgn}(\sigma),
\end{equation}
the second term is \(- f_{\sigma(ij)}\) (\( \sigma(ij) \) should be read as product of permutations). Consequently
\begin{equation}
\frac{\partial }{\partial x_i}  \langle f_{\sigma} \rangle = y_{\sigma(i)} \langle f_{\sigma} \rangle - \sum_{j \ne i}^{} \frac{\langle f_{\sigma}\rangle - \langle f_{\sigma(ij)}\rangle}{x_i - x_j}.
\end{equation}
The final step is to exploit the permutation covariance of  \(\langle f_{\sigma(ij)}\rangle\)
\begin{equation}
\begin{split}
\langle f_{\sigma(ij)}\rangle &= \int  \frac{\operatorname{sgn}(\sigma(ij))}{\det U} \prod_{k =1}^{N} U_{k ,\sigma(ij)(k)} e^{\operatorname{tr} (X U Y U^{-1})}dU\\
&=   \int  \frac{\operatorname{sgn}(\sigma)}{\det (P_{ij}U)} \prod_{k =1}^{N} (P_{ij}U)_{k \sigma(k)} e^{\operatorname{tr} (X U Y U^{-1})}dU\\
&= \int  \frac{\operatorname{sgn}(\sigma)}{\det U} \prod_{k =1}^{N} U_{k \sigma(k)} e^{\operatorname{tr} (P_{ij}X P_{ij}^{-1}U Y U^{-1})}dU\\
&= s_{ij}^{(x)}\langle f_{\sigma}\rangle,
\end{split}
\end{equation}
so \(\langle f_{\sigma}\rangle\) satisfies precisely the Dunkl eigenfunction equation
\begin{equation}
D_i^{(x)}\langle f_{\sigma}\rangle = y_{\sigma(i)} \langle f_{\sigma}\rangle.
\end{equation}
This permutation covariance also implies that
\begin{equation}
\langle f_{\sigma(ij)}\rangle = \langle f_{\sigma}\rangle, \qquad \text{when } \mathbf{x} = \mathbf{0}.
\end{equation}
Since transpositions generate \(S_N\), all \(N!\) averages must be equal at \(\mathbf{x} = 0\).
By determinant expansion
\begin{equation}
\sum_{\sigma \in S_N}^{}f_{\sigma}(U) = 1,
\end{equation}
hence
\begin{equation}
\langle f_{\sigma}\rangle|_{\mathbf{x} = \mathbf{0}} = \frac{1}{N!}.
\end{equation}
Uniqueness of the analytic solution of the Dunkl equations therefore gives
\begin{equation}
\langle f_{\sigma}\rangle = \frac{1}{N!} K(\mathbf{x}, \sigma \mathbf{y}).
\end{equation}

Next, fix pairwise distinct \(i_1, \dots, i_n\) and \(j_1, \dots, j_n\). Summing the last equations over permutations satisfying \(\sigma(i_m) = j_m\) for all \(m\) gives
\begin{equation}
\frac{1}{N!} \sum_{\sigma \in S_N \atop \sigma(i_m) = j_m \forall m}^{}K_{\sigma} = \left\langle \frac{\prod_{k = 1}^{n}U_{i_k j_k}}{\det U} \sum_{\sigma \in S_N \atop \sigma(i_m) = j_m \forall m}^{} \operatorname{sgn}(\sigma) \prod_{l \not\in \mathbf{i}}^{}U_{l \sigma(l)}\right\rangle
\end{equation}
By Jacobi's complementary-minor identity,
\begin{equation}
\begin{split}
\frac{1}{\det U} \sum_{\sigma \in S_N \atop \sigma(i_m) = j_m \forall m}^{} \operatorname{sgn}(\sigma) \prod_{l \not\in \mathbf{i}}^{} U_{l \sigma(l)} &= \det [(U^{-1})_{j_m i_k}]_{m,k = 1}^n\\
&= \overline{\det[U_{i_m j_k}]_{m,k = 1}^n}
\end{split}
\end{equation}
Therefore,
\begin{equation}
\boxed{\left\langle \left( \prod_{k = 1}^{n} U_{i_kj_k} \right) \overline{\det(U_{i_m j_k})} \right\rangle = \frac{1}{N!} \sum_{\sigma \in S_N \atop \sigma(i_k) = j_k \forall k}^{}K_{\sigma}.}
\end{equation}
This allows us to calculate the following antisymmetrized generating function
\begin{equation}
\begin{split}
\MoveEqLeft\sum_{\sigma \in S_n}^{}\operatorname{sgn}(\sigma) W_{\sigma}\\
&= \sum_{\mathbf i,\mathbf j\in[N]^n}
\prod_{k=1}^n
\frac1{(u_k-x_{i_k})(v_k-y_{j_k})}\left\langle
\prod_{k=1}^n U_{i_k j_k}
\sum_{\rho\in S_n}\operatorname{sgn}(\rho)
\prod_{k=1}^n\overline{U_{i_k j_{\rho(k)}}}
\right\rangle\\
&= \sum_{\mathbf i,\mathbf j\in[N]^n}
\frac{
\displaystyle\left\langle
\left(\prod_{k=1}^n U_{i_k j_k}\right)
\overline{\det[U_{i_k j_l}]_{k,l=1}^n}
\right\rangle
}{
\displaystyle\prod_{k=1}^n
(u_k-x_{i_k})(v_k-y_{j_k})}.
\end{split}
\end{equation}
If any two \(i_k\)'s or any two \(j_k\)'s coincide, the determinant vanishes. Thus
\begin{equation}
\begin{split}
\sum_{\sigma \in S_n}^{}\operatorname{sgn}(\sigma) W_{\sigma} &= \frac{1}{N!} \sum_{\substack{\mathbf i,\mathbf j\\ i_k \text{ distinct}\\
j_k \text{ distinct}}} \sum_{\sigma \in S_N \atop \sigma(i_k) = j_k \forall k }^{}
\frac{
\displaystyle  K_{\sigma}
}{
\displaystyle \prod_{k=1}^n
(u_k-x_{i_k})(v_k-y_{j_k})}\\
&= \frac{1}{N!}\sum_{\sigma \in S_N}^{}K_{\sigma} \sum_{\substack{\mathbf i,\mathbf j\\ i_k \text{ distinct}\\
j_k = \sigma(i_k)}}
\displaystyle \prod_{k=1}^n\frac{
\displaystyle  1
}{
(u_k-x_{i_k})(v_k-y_{j_k})}.
\end{split}
\end{equation}
We thus obtain the \emph{antisymmetrization identity}
\begin{equation}
  \label{eq:aii}
\boxed{\sum_{\sigma \in S_n}^{}\operatorname{sgn}(\sigma) W_{\sigma} = \frac{1}{N!}\sum_{\sigma \in S_N}^{}K_{\sigma} \sum_{i_1, \dots, i_n \in [N]\atop \text{pairwise distinct}}
\displaystyle \prod_{k=1}^n\frac{
\displaystyle  1
}{
(u_k-x_{i_k})(v_k-y_{\sigma(i_k)})}.}
\end{equation}
In the two-point case one then has (\ref{eq:w1uv}) and (\ref{eq:uij2}).
\section{Ward identities}
\label{sec:ward-identities}
This section is devoted to the derivation of the Ward identities (\ref{eq:wii}) for generating functions of IZ correlators. These identities are the crucial part of finding all the \( W_{\sigma} \) expressions (as it was done in (\ref{eq:wi4}) in the four-point case) in terms of Dunkl kernels starting from \( \mathscr{A} = \sum_{\sigma}^{}\operatorname{sgn}(\sigma) W_{\sigma} \), already known thanks to the derived antisymmetrization identity (\ref{eq:ai}).

\subsection{Schwinger-Dyson equation for the IZ integral}
First of all, let us recall the derivation of Ward identities for Hermitian matrix integrals. Let \(X = X^{\dagger}\), the flat Lebesgue measure
\begin{equation}
dX = \prod_{i}^{}dX_{ii} \prod_{i<j}^{}d \operatorname{Re}X_{ij}d \operatorname{Im}X_{ij}
\end{equation}
is invariant under translations
\begin{equation}
X \mapsto X + A, \qquad A = A^{\dagger}.
\end{equation}
Therefore
\begin{equation}
\int dX F(X + tA) = \int dX F(X).
\end{equation}
Differentiating with respect to \(t\) at zero gives
\begin{equation}
\operatorname{tr} \left( A \int dX \frac{\partial F}{\partial X} \right)  = 0.
\end{equation}
Since \(A\) is arbitrary, we obtain
\begin{equation}
\int dX \frac{\partial }{\partial X}F  = 0
\end{equation}
assuming sufficiently fast decay at infinity.

In the case of unitary matrices \(U \in U(N)\) additive translations \(U \mapsto U + A\) do not preserve unitarity. Instead, the Haar measure is invariant under multiplication
\begin{equation}
U \mapsto VU, \qquad V \in U(N).
\end{equation}
Writing \(V = e^{tA}\), \(A^{\dagger} = - A\) we obtain
\begin{equation}
\int dU F(e^{tA} U) = \int dU F(U).
\end{equation}
Thus,
\begin{equation}
\begin{split}
0 &= \left.\frac{d}{dt}\int dU F(e^{tA}U)\right|_{t = 0}\\
&= \left.\operatorname{tr} \left(\int dU  \frac{\partial F}{\partial U} e^{tA}AU\right)\right|_{t = 0}\\
&= \operatorname{tr} \left( A \int dU \, U \frac{\partial F}{\partial U}  \right).
\end{split}
\end{equation}
The expression is complex-linear in \(A\). Since anti-Hermitian matrices span all complex matrices over \(\mathbb C\), the identity extends to arbitrary complex matrices \(A\), so we have
\begin{equation}
\label{eq:wi}
\int dU\, U \frac{\partial }{\partial U} F  = 0.
\end{equation}
Next, we promote \(U \in U(N)\) in the integrand to \(U \in GL(N, \mathbb{C})\), so
\begin{equation}
\frac{\partial U_{ij}}{\partial U_{kl}} = \delta_{ik}\delta_{jl},
\end{equation}
and \(F(U, U^{\dagger}) \mapsto F(U, U^{-1})\). The directional derivative defined above ensures correctness of the subsequent restriction back to \(U(N)\). The second rule of matrix calculus of use here is
\begin{equation}
\frac{\partial (U^{-1})_{ij}}{\partial U_{kl}} = -(U^{-1})_{ik}(U^{-1})_{lj}.
\end{equation}
Thus
\begin{equation}
\label{eq:uduu}
\left( U\frac{\partial }{\partial U}  \right)_{ij} U_{kl}= \delta_{kj}U_{il},
\end{equation}
and
\begin{equation}
\label{eq:udiu}
\left( U \frac{\partial }{\partial U}  \right)_{ij} (U^{-1})_{kl} =- \delta_{il}(U^{-1})_{kj}.
\end{equation}
In terms of the matrix units \((E_{ij})_{kl} = \delta_{ik}\delta_{jl}\)
\begin{equation}
\left( U \frac{\partial }{\partial U}  \right)_{ij}U = E_{ji} U,
\end{equation}
and
\begin{equation}
\left( U \frac{\partial }{\partial U}  \right)_{ij} U^{-1} = - U^{-1} E_{ji}.
\end{equation}
Next comes the differentiation of the exponent
\begin{equation}
\begin{split}
\left( U \frac{\partial }{\partial U} \right)_{ij} \operatorname{tr}(XUYU^{-1}) &=\left(  U \frac{\partial }{\partial U} \right)_{ij} \sum_{k,l}^{}x_ky_l U_{kl}(U^{-1})_{lk}\\
&= \sum_{k,l}^{} x_k y_l\left( \delta_{kj} U_{il}(U^{-1})_{lk} - \delta_{ik}U_{kl}(U^{-1})_{lj} \right)\\
&=(x_j - x_i) \sum_{l}^{}y_lU_{il} (U^{-1})_{lj}\\
&=(x_j - x_i)(UYU^{-1})_{ij}.
\end{split}
\end{equation}
Substituting \(F \exp \operatorname{tr}(XUYU^{-1})\) into the Ward identity (\ref{eq:wi}) and using the product rule gives
\begin{equation}
\label{eq:sd}
\boxed{\left\langle \left(  U\frac{\partial }{\partial U} \right)_{ij}  F  \right\rangle = (x_i - x_j) \left\langle F(UYU^{-1})_{ij} \right\rangle.}
\end{equation}
This is the fundamental Schwinger-Dyson equation for the IZ integral.
\subsection{Ward identities for generating functions: Corresponding \( F \) and the right-hand side}
We want Ward identities for \(W_{\sigma}(\mathbf{u},\mathbf{v})\). In order for (\ref{eq:sd}) to be non-zero, \(F\) should transform as \(U_{jk}\overline{U_{ik}}\) in \(i\) and \(j\) indices, or as a linear combination of such quantities. To remain close to the \(W_{\sigma}(\mathbf{u}, \mathbf{v})\) expression we just fix \(a\) and remove the resolvent \(1/(u_a -X)\) from \(W_{\sigma}(\mathbf{u},\mathbf{v})\) along with the surrounding trace
\begin{equation}
\boxed{\begin{split}
F =&\left( U \frac{1}{v_a - Y} U^{-1}  \frac{1}{u_{\sigma^{-1}(a)} - X} U \frac{1}{v_{\sigma^{-1}(a)} - Y} U^{-1} \right.\\
&\left.\cdots \frac{1}{u_{\sigma(a)} - X} U \frac{1}{v_{\sigma(a)} - Y} U^{-1} \right)_{ji} \prod_{c \in \operatorname{cycles}(\sigma)\atop a \not\in c}^{}\operatorname{tr} \left( \prod_{b \in c} \frac{1}{u_b - X} U \frac{1}{v_b - Y} U^{-1} \right).
\end{split}}
\end{equation}
Moreover, since
\begin{equation}
 \frac{x_i - x_j}{(u_a - x_i)(u_a - x_j)}  = \frac{1}{u_a - x_i} - \frac{1}{u_a- x_j},
\end{equation}
we therefore sum (\ref{eq:sd}) multiplied by \((u_a - x_i)^{-1}(u_a - x_j)^{-1}\) over \(i\) and \(j\) to obtain something close to \(W_{\sigma}(\mathbf{u},\mathbf{v})\) on the right-hand side
\begin{equation}
\label{eq:raw}
\begin{split}
\MoveEqLeft\sum_{i,j}^{} \frac{(x_i - x_j)\left\langle F(UYU^{-1})_{ij} \right\rangle}{(u_a - x_i)(u_a - x_j)}\\
 &=
 \begin{multlined}[t]
\left\langle \operatorname{tr} \left( \frac{1}{u_{a} - X} \left[ UYU^{-1},U \frac{1}{v_{a} - Y} U^{-1} \cdots \frac{1}{u_{\sigma(a)} - X} U \frac{1}{v_{\sigma(a)} - Y} U^{-1} \right]\right)\right.\\
 \times\left.\prod_{c \in \operatorname{cycles}(\sigma)\atop a \not\in c}^{}\operatorname{tr} \left( \prod_{b \in c} \frac{1}{u_b - X} U \frac{1}{v_b - Y} U^{-1} \right) \right\rangle.
\end{multlined}
\end{split}
\end{equation}
Since
\begin{equation}
\begin{split}
 UYU^{-1} U \frac{1}{v_a - Y} U^{-1}  &=   U \frac{1}{v_a - Y} U^{-1} UYU^{-1} \\
&= U\frac{v_a}{v_a - Y}U^{-1} - I,
\end{split}
\end{equation}
we find
\begin{equation}
\label{eq:rawc}
\begin{split}
\MoveEqLeft\left[ UYU^{-1},U \frac{1}{v_{a} - Y} U^{-1} \cdots \frac{1}{u_{\sigma(a)} - X} U \frac{1}{v_{\sigma(a)} - Y} U^{-1} \right] \\
&=
\begin{multlined}[t]
(v_a - v_{\sigma(a)}) U \frac{1}{v_{a} - Y} U^{-1} \cdots \frac{1}{u_{\sigma(a)} - X} U \frac{1}{v_{\sigma(a)} - Y} U^{-1}\\
- \frac{1}{u_{\sigma^{-1}(a)} - X} U \frac{1}{v_{\sigma^{-1}(a)} - Y} U^{-1} \cdots \frac{1}{u_{\sigma(a)} - X} U \frac{1}{v_{\sigma(a)} - Y} U^{-1}\\
+ U \frac{1}{v_a - Y} U^{-1}  \frac{1}{u_{\sigma^{-1}(a)} - X} U \frac{1}{v_{\sigma^{-1}(a)} - Y} U^{-1} \cdots \frac{1}{u_{\sigma(a)} - X}.
\end{multlined}
\end{split}
\end{equation}
Let \(\sigma\setminus a\) denote the permutation obtained by deleting \(a\) from its cycle. For example,
\begin{equation}
(1234)\setminus 2=(134).
\end{equation}
The deleted label contributes no resolvent and no trace. Since
\begin{equation}
\label{eq:ri}
\frac{1}{u_a - X} \frac{1}{u_b - X} = \frac{1}{u_a - u_b} \left( \frac{1}{u_b - X} - \frac{1}{u_a - X} \right),
\end{equation}
the last two terms of (\ref{eq:raw}) after applying (\ref{eq:rawc}) give
\begin{align}
\begin{split}
\MoveEqLeft
\left\langle \operatorname{tr} \left( \frac{1}{u_a - X}  \frac{1}{u_{\sigma^{-1}(a)} - X} U \frac{1}{v_{\sigma^{-1}(a)} - Y} U^{-1} \cdots \frac{1}{u_{\sigma(a)} - X} U \frac{1}{v_{\sigma(a)} - Y} U^{-1} \right)\right.\\
&\times \left. \prod_{c \in \operatorname{cycles}(\sigma)\atop a \not\in c}^{}\operatorname{tr} \left( \prod_{b \in c} \frac{1}{u_b - X} U \frac{1}{v_b - Y} U^{-1} \right) \right\rangle
\\
&= \frac{(1 - s_{a\sigma^{-1}(a)})W_{\sigma\setminus a}}{u_a - u_{\sigma^{-1}(a)}},
\end{split}\\
\begin{split}
\MoveEqLeft \left\langle \operatorname{tr} \left( \frac{1}{u_a - X}   U \frac{1}{v_{a} - Y} U^{-1} \cdots \frac{1}{u_{\sigma(a)} - X} \right)\right.\\
&\times \left. \prod_{c \in \operatorname{cycles}(\sigma)\atop a \not\in c}^{}\operatorname{tr} \left( \prod_{b \in c} \frac{1}{u_b - X} U \frac{1}{v_b - Y} U^{-1} \right) \right\rangle\\
&= \frac{(s_{a\sigma(a)} - 1) W_{\sigma\setminus\sigma(a)}}{u_a - u_{\sigma(a)}},
\end{split}
\end{align}
where \(s_{ab}\) exchanges \(u_a\) and \(u_b\). Hence
\begin{equation}
\begin{split}
\MoveEqLeft
 \begin{multlined}[t]
\left\langle \operatorname{tr} \left( \frac{1}{u_{a} - X} \left[ UYU^{-1},U \frac{1}{v_{a} - Y} U^{-1} \cdots \frac{1}{u_{\sigma(a)} - X} U \frac{1}{v_{\sigma(a)} - Y} U^{-1} \right]\right)\right.\\
 \times\left.\prod_{c \in \operatorname{cycles}(\sigma)\atop a \not\in c}^{}\operatorname{tr} \left( \prod_{b \in c} \frac{1}{u_b - X} U \frac{1}{v_b - Y} U^{-1} \right) \right\rangle
\end{multlined}\\
&= \boxed{(v_a - v_{\sigma(a)}) W_{\sigma} - \frac{(1 - s_{a\sigma^{-1}(a)})W_{\sigma\setminus a}}{u_a - u_{\sigma^{-1}(a)}} - \frac{(1 - s_{a\sigma(a)}) W_{\sigma\setminus\sigma(a)}}{u_a - u_{\sigma(a)}}.}
\end{split}
\end{equation}
\subsection{Ward identities for generating functions:  Left-hand side}
We next evaluate the left-hand side. After the prescribed summation it becomes
\begin{equation}
\left\langle \sum_{i,j}^{} \frac{1}{u_a - x_i} \left( U \frac{\partial }{\partial U}  \right)_{ij} \frac{1}{u_a - x_j} F \right\rangle
\end{equation}
The derivative \(\left(  U\frac{\partial }{\partial U} \right)_{ij}  F\) is obtained by differentiating each \(Y\)-resolvent in the product. For the resolvent itself we have
\begin{equation}
\left( U \frac{\partial }{\partial U}  \right)_{ij} \left( U\frac{1}{v_b - Y}U^{-1} \right) = \left[ E_{ji}, U \frac{1}{v_b - Y} U^{-1} \right].
\end{equation}
Using the definition of matrix unit
\begin{equation}
\left( A E_{ji} B \right)_{ji} = A_{jj} B_{ii},
\end{equation}
consequently
\begin{equation}
\sum_{i,j}^{} \frac{(A E_{ji} B)_{ji}}{(u_a - x_i)(u_a - x_j)} = \operatorname{tr} \left( \frac{1}{u_a - X}A \right) \operatorname{tr} \left( \frac{1}{u_a - X} B \right).
\end{equation}
Similarly, since
\begin{equation}
\operatorname{tr} \left( E_{ji} A \right) = A_{ij},
\end{equation}
we have
\begin{equation}
\label{eq:aeb}
\sum_{i,j}^{} \frac{A_{ji} \operatorname{tr}(E_{ji} B)}{(u_a - x_i)(u_a - x_j)} = \operatorname{tr} \left( \frac{1}{u_a - X}A \frac{1}{u_a - X} B \right) .
\end{equation}
We will need these rules in what follows. Let us divide the following differentiation process in two separate steps.
\subsubsection*{Step 1. Untraced factor: Cut}
\label{sec:step-1-non-traced-piece-cut}
We first differentiate a resolvent in the untraced factor. Let us write the untraced factor of \(F\) as \(A U (v_b - Y)^{-1} U^{-1} B\). For it we have
\begin{equation}
\begin{split}
\MoveEqLeft \sum_{i,j}^{} \frac{1}{u_a - x_i} \frac{1}{u_a - x_j} \left(  A  \left[ \left( U \frac{\partial }{\partial U}  \right)_{ij} U \frac{1}{v_b - Y} U^{-1} \right] B  \right)_{ji} \\
&=
\begin{multlined}[t]
 \operatorname{tr} \left( \frac{1}{u_a - X} A \right) \operatorname{tr} \left( \frac{1}{u_a - X} U\frac{1}{v_b - Y}U^{-1} B \right) \\
 - \operatorname{tr} \left( \frac{1}{u_a - X} A U\frac{1}{v_b - Y}U^{-1} \right) \operatorname{tr} \left( \frac{1}{u_a - X} B \right) .
\end{multlined}
\end{split}
\end{equation}

Let us write the untraced factor of \(F\) as \(A (u_b - X)^{-1} B\). Differentiation of two \(Y\) resolvents around \((u_b - X)^{-1}\) gives four terms, two of which are exactly \(-AE_{ji}(u_b - X)^{-1} B + A(u_b - X)^{-1}E_{ji} B\). Performing the appropriate sums over \(i\) and \(j\), we obtain
\begin{equation}
\begin{split}
\MoveEqLeft\sum_{i,j}^{} \frac{(A (u_b - X)^{-1} E_{ji} B - A E_{ji} (u_b - X)^{-1} B)_{ji}}{(u_a - x_i ) (u_a - x_j)} \\
&=
\begin{multlined}[t]
\operatorname{tr} \left( \frac{1}{u_a - X} A \frac{1}{u_b - X} \right) \operatorname{tr} \left( \frac{1}{u_a - X} B \right) \\
- \operatorname{tr} \left( \frac{1}{u_a - X} A \right) \operatorname{tr} \left( \frac{1}{u_a - X} \frac{1}{u_b - X} B \right).
\end{multlined}
\end{split}
\end{equation}
By cyclicity of trace and (\ref{eq:ri}) this becomes
\begin{equation}
\frac{\operatorname{tr}\left( \frac{1}{u_b - X} A \right) \operatorname{tr} \left( \frac{1}{u_a -X}B \right) - \operatorname{tr} \left( \frac{1}{u_a - X}A \right) \operatorname{tr} \left( \frac{1}{u_b - X} B \right)}{u_a - u_b}.
\end{equation}
This is precisely
\begin{equation}
\frac{s_{ab} - 1}{u_a - u_b}\operatorname{tr} \left( \frac{1}{u_a - X}A \right) \operatorname{tr} \left( \frac{1}{u_b - X} B \right).
\end{equation}
After including the remaining traces and taking the average, we obtain
\begin{equation}
\boxed{\frac{s_{ab} - 1}{u_a - u_b} W_{\sigma(ab)}.}
\end{equation}
The two endpoint terms in the differentiation of the untraced factor cancel after summation.
\((ab)\) applied to \(\sigma\) \emph{cuts} the \(a\) cycle into two represented by
\begin{equation}
\operatorname{tr} \left( \frac{1}{u_a - X}A \right) \operatorname{tr} \left( \frac{1}{u_b - X} B \right).
\end{equation}
\subsubsection*{Step 2. Traced factor: Join}
\label{sec:step-2-traced-piece-join}

For the traced part we will differentiate one of the remaining cycles of \(F\). Now let us denote the entire untraced factor as \(A\), and the chosen cycle as \(\operatorname{tr} \left(  \frac{1}{u_b - X} B \right)\). Again, the \(U\) derivatives around \(\frac{1}{u_b - X}\) after summation via (\ref{eq:aeb}) give
\begin{equation}
\begin{split}
\MoveEqLeft\operatorname{tr} \left( \frac{1}{u_a - X} \frac{1}{u_b - X} A \frac{1}{u_a - X} B \right) - \operatorname{tr} \left( \frac{1}{u_a - X} A \frac{1}{u_a - X} \frac{1 }{u_b - X} B \right)\\
&= \frac{\operatorname{tr} \left( \frac{1}{u_b - X} A \frac{1}{u_a- X}B \right) - \operatorname{tr} \left( \frac{1}{u_a - X}A \frac{1}{u_b - X}B \right)}{u_a - u_b}.
\end{split}
\end{equation}
Consequently, the contribution is again
\begin{equation}
\boxed{\frac{s_{ab} - 1}{u_a - u_b} W_{\sigma(ab)},}
\end{equation}
but now multiplication by \((ab)\) \emph{joins} the two cycles of \(\sigma\) into the one represented by
\begin{equation}
\operatorname{tr} \left( \frac{1}{u_a - X}A \frac{1}{u_b - X}B \right).
\end{equation}

\subsubsection*{The answer}
Combining all contributions from the derivatives of the \(Y\)-resolvents, we obtain
\begin{equation}
\left\langle \sum_{i,j}^{} \frac{1}{u_a - x_i} \left( U \frac{\partial }{\partial U}  \right)_{ij} \frac{1}{u_a - x_j} F \right\rangle = \boxed{- \sum_{b \ne a}^{} \frac{1 - s_{ab}}{u_a - u_b} W_{\sigma(ab)}.}
\end{equation}
The final Ward identity then becomes
\begin{equation}
  \label{eq:wiii}
\boxed{
\begin{multlined}[t]
(v_{\sigma(a)} - v_a) W_{\sigma} = \sum_{b \ne a}^{} \frac{1 - s_{ab}}{u_a - u_b} W_{\sigma(ab)} - \frac{(1 - s_{a\sigma^{-1}(a)})W_{\sigma\setminus a}}{u_a - u_{\sigma^{-1}(a)}}\\
 - \frac{(1 - s_{a\sigma(a)}) W_{\sigma\setminus\sigma(a)}}{u_a - u_{\sigma(a)}}.
\end{multlined}
}
\end{equation}
If \(a\) is a fixed point, the Ward identity instead becomes
\begin{equation}
\boxed{\sum_{b \ne a}^{} \frac{1 - s_{ab}}{u_a - u_b} W_{\sigma(ab)} = 0}
\end{equation}
(generic Ward identity would instead contain undefined \( 0/0 \) expressions when \( \sigma(a) = a \)).
Together with the antisymmetrization identity this is enough to express all correlators in terms of the Dunkl kernel. See e.g. Section \ref{subsec:ctdk} and the following one.
\section{Four-point correlators}
\label{sec:four-point}

We start with equations (\ref{eq:w1uv}), (\ref{eq:w12}), and (\ref{eq:w122}) and proceed by computing the residues.
Let us introduce
\begin{equation}
h_{ij}^{\sigma} = \frac{1}{(u_i - x_j)(v_i - y_{\sigma(j)})}.
\end{equation}
From the two-point calculation (\ref{eq:w1uv}) we know that
\begin{equation}
W_{(i)} = \frac{1}{N!} \sum_{\sigma \in S_N}^{}K_{\sigma} \sum_{j}^{} h^{\sigma}_{ij}.
\end{equation}
\(\mathscr A\) in this notation becomes
\begin{equation}
\mathscr A = \frac{1}{N!} \sum_{\sigma \in S_{N}}^{}K_{\sigma} \sum_{i \ne j}^{} h_{1 i}^{\sigma} h_{2j}^{\sigma}.
\end{equation}
Using
\begin{equation}
\frac{1 - s_{12}}{(v_2 - v_1)(u_1 - u_2)} (h_{1i}^{\sigma} + h_{2i}^\sigma) = - h^{\sigma}_{1i}h_{2i}^{\sigma},
\end{equation}
and
\begin{equation}
\frac{1 - s_{12}}{(v_2 - v_1)(u_1 - u_2)} (h_{1i}^{\sigma} h_{2j}^{\sigma} + h_{1j}^{\sigma} h_{2i}^{\sigma}) = - (x_i - x_j)(y_{\sigma(i)} - y_{\sigma(j)})h_{1i}^{\sigma} h_{2i}^{\sigma} h_{1j}^{\sigma} h_{2j}^{\sigma},
\end{equation}
we obtain
\begin{equation}
 W_{(12)}
=\frac1{N!}\sum_\sigma K_\sigma
\left[
\sum_i h_{1i}^{\sigma}h_{2i}^{\sigma}
-\sum_{i<j}(x_i - x_j)(y_{\sigma(i)} - y_{\sigma(j)})
\prod_{k=1}^2h_{ki}^{\sigma}h_{kj}^{\sigma}
\right],
\end{equation}
and
\begin{equation}
 W_{(1)(2)}
=\frac1{N!}\sum_\sigma K_\sigma
\left[
\sum_{i,j}h_{1i}^{\sigma}h_{2j}^{\sigma}
-\sum_{i<j}(x_i - x_j)(y_{\sigma(i)} - y_{\sigma(j)})
\prod_{k=1}^2h_{ki}^{\sigma}h_{kj}^{\sigma}
\right].
\end{equation}
Let \(\mathbf{i} = (i,k)\) and \(\mathbf{j} = (j,l)\). Taking the corresponding residues of the generating functions yields
\begin{equation}
C_{\mathbf{ij}}^{(12)}
=\frac1{N!}\sum_\sigma K_\sigma
\left[
\delta_{ik}\delta_{jl}\delta_{j,\sigma(i)}
-Q^{\sigma}_{\mathbf{i}\mathbf{j}}
\right],
\end{equation}
and
\begin{equation}
C^{(1)(2)}_{\mathbf{ij}}
=\frac1{N!}\sum_\sigma K_\sigma
\left[
\delta_{j,\sigma(i)}\delta_{l,\sigma(k)}
-Q^{\sigma}_{\mathbf{i}\mathbf{j}}
\right],
\end{equation}
where
\begin{equation}
Q^{\sigma}_{\mathbf{i}\mathbf{j}}
=
\sum_{r<s}
\frac{
(\delta_{ir}-\delta_{is})
(\delta_{kr}-\delta_{ks})
(\delta_{j,\sigma(r)}-\delta_{j,\sigma(s)})
(\delta_{l,\sigma(r)}-\delta_{l,\sigma(s)})
}{(x_r - x_s)(y_{\sigma(r)} - y_{\sigma(s)})}.
\end{equation}
Substitution yields the four cases in (\ref{eq:c2})-(\ref{eq:cn}).
\subsection*{Examples}
\label{sec:examples}

\begin{itemize}
\item \(N=1\). Only the same-entry case exists:
\begin{equation}
\left\langle |U_{11}|^4\right\rangle=e^{x_1y_1}.
\end{equation}
\item \(N=2\). Let \((i,k)\) and \((j,l)\) be permutations
of \((1,2)\), indexing rows and columns, respectively.

The distinct-row, distinct-column cases are
\begin{equation}
\begin{aligned}
\left\langle U_{ij}U_{kl}
\overline{U_{il}}\overline{U_{kj}}\right\rangle
&=
\frac{
(2-x_{ik}y_{jl})e^{x_i y_j+x_k y_l}
-(x_{ik}y_{jl}+2)e^{x_i y_l+x_k y_j}
}{x_{ik}^{3}y_{jl}^{3}},
\\[2mm]
\left\langle |U_{ij}|^2|U_{kl}|^2\right\rangle
&=
\frac{
(x_{ik}^{2}y_{jl}^{2}-2x_{ik}y_{jl}+2)
e^{x_i y_j+x_k y_l}
-2e^{x_i y_l+x_k y_j}
}{x_{ik}^{3}y_{jl}^{3}}.
\end{aligned}
\end{equation}
The same-row and same-column cases are
\begin{equation}
\begin{aligned}
&\left\langle |U_{ij}|^2|U_{il}|^2\right\rangle
=\left\langle |U_{ij}|^2|U_{kj}|^2\right\rangle
\\[1mm]
&\quad=
\frac{
(x_{ik}y_{jl}-2)e^{x_i y_j+x_k y_l}
+(x_{ik}y_{jl}+2)e^{x_i y_l+x_k y_j}
}{x_{ik}^{3}y_{jl}^{3}}.
\end{aligned}
\end{equation}
The same-entry case is
\begin{equation}
\left\langle |U_{ij}|^4\right\rangle
=
\frac{
(x_{ik}^{2}y_{jl}^{2}-2x_{ik}y_{jl}+2)
e^{x_i y_j+x_k y_l}
-2e^{x_i y_l+x_k y_j}
}{x_{ik}^{3}y_{jl}^{3}}.
\end{equation}

\item \(N=3\). Let \((i,k,m)\) and \((j,l,n)\) be permutations
of \((1,2,3)\), indexing rows and columns, respectively.

\emph{Distinct rows and columns}
\begin{equation}
\begin{aligned}
&\left\langle U_{ij}U_{kl}
\overline{U_{il}}\overline{U_{kj}}\right\rangle
\\
&=
\frac{2}{
x_{ik}^{3}x_{im}^{2}x_{km}^{2}
y_{jl}^{3}y_{jn}^{2}y_{l n}^{2}}
\Bigl\{
\\
&\quad
\Bigl[
(2-x_{ik}y_{jl})(x_{im}y_{jn}-1)
\\
&\qquad (x_{km}y_{l n}-1)+2
\Bigr]e^{x_i y_j+x_k y_l+x_m y_n}
\\
&\quad-
\Bigl[
(x_{ik}y_{jl}+2)(x_{im}y_{l n}-1)
\\
&\qquad (x_{km}y_{jn}-1)+2
\Bigr]e^{x_i y_l+x_k y_j+x_m y_n}
\\
&\quad+
\Bigl[
(2-x_{ik}y_{jl})(x_{im}y_{jn}-1)
\\
&\qquad -2x_{km}y_{l n}-2
\Bigr]e^{x_i y_j+x_k y_n+x_m y_l}
\\
&\quad-
\Bigl[
(x_{ik}y_{jl}-1)(x_{km}y_{l n}-1)
\\
&\qquad +x_{ik}y_{jn}+x_{km}y_{jl}+x_{im}y_{jn}+3
\Bigr]e^{x_i y_n+x_k y_l+x_m y_j}
\\
&\quad+
\Bigl[
-(x_{ik}y_{jl}+1)(x_{im}y_{l n}-1)
\\
&\qquad +x_{km}y_{jn}-x_{ik}y_{l n}+x_{km}y_{jl}+3
\Bigr]e^{x_i y_l+x_k y_n+x_m y_j}
\\
&\quad+
\Bigl[
-(x_{ik}y_{jl}+1)(x_{km}y_{jn}-1)
\\
&\qquad +x_{im}y_{l n}-x_{km}y_{jl}+x_{ik}y_{l n}+3
\Bigr]e^{x_i y_n+x_k y_j+x_m y_l}
\Bigr\}.
\end{aligned}
\end{equation}

\emph{Distinct rows and columns }
\begin{equation}
\begin{aligned}
&\left\langle |U_{ij}|^2|U_{kl}|^2\right\rangle
\\
&=
\frac{2}{
x_{ik}^{3}x_{im}^{2}x_{km}^{2}
y_{jl}^{3}y_{jn}^{2}y_{l n}^{2}}
\Bigl\{
\\
&\quad
\Bigl[
(x_{ik}^{2}y_{jl}^{2}-2x_{ik}y_{jl}+2)
\\
&\qquad (x_{im}y_{jn}-1)(x_{km}y_{l n}-1)
\\
&\qquad -x_{ik}y_{jl}+2
\Bigr]e^{x_i y_j+x_k y_l+x_m y_n}
\\
&\quad-
\Bigl[
2(x_{im}y_{jn}-1)(x_{km}y_{l n}-1)
\\
&\qquad +x_{ik}y_{jl}+2
\Bigr]e^{x_i y_l+x_k y_j+x_m y_n}
\\
&\quad+
\Bigl[
(x_{ik}^{2}y_{jl}^{2}-2x_{ik}y_{jl}+2)(x_{im}y_{jn}-1)
\\
&\qquad +(x_{ik}y_{jl}-2)(x_{km}y_{l n}+1)
\Bigr]e^{x_i y_j+x_k y_n+x_m y_l}
\\
&\quad+
\Bigl[
(x_{ik}y_{jl}-1)
\bigl((x_{ik}y_{jl}-1)(x_{km}y_{l n}-1)+x_{im}y_{jn}+1\bigr)
\\
&\qquad -x_{ik}y_{jn}-x_{km}y_{jl}-2
\Bigr]e^{x_i y_n+x_k y_l+x_m y_j}
\\
&\quad+
\Bigl[
(x_{ik}y_{jl}-1)(x_{ik}y_{l n}-x_{km}y_{jl}-2)
\\
&\qquad -(x_{ik}y_{jl}+1)(x_{im}y_{l n}-1)+x_{km}y_{jn}+1
\Bigr]e^{x_i y_l+x_k y_n+x_m y_j}
\\
&\quad+
\Bigl[
(x_{ik}y_{jl}-1)(x_{km}y_{jl}-x_{ik}y_{l n}-2)
\\
&\qquad -(x_{ik}y_{jl}+1)(x_{km}y_{jn}-1)+x_{im}y_{l n}+1
\Bigr]e^{x_i y_n+x_k y_j+x_m y_l}
\Bigr\}.
\end{aligned}
\end{equation}

\emph{Same row}
\begin{equation}
\begin{aligned}
&\left\langle |U_{ij}|^2|U_{il}|^2\right\rangle
\\
&=
\frac{2}{
x_{ik}^{3}x_{im}^{3}x_{km}
y_{jl}^{3}y_{jn}^{2}y_{l n}^{2}}
\Bigl\{
\\
&\quad
(x_{ik}y_{jl}-2)
\left[(x_{im}y_{jn}-1)(x_{im}y_{l n}-1)+1\right]
e^{x_i y_j+x_k y_l+x_m y_n}
\\
&\quad+
(x_{ik}y_{jl}+2)
\left[(x_{im}y_{jn}-1)(x_{im}y_{l n}-1)+1\right]
e^{x_i y_l+x_k y_j+x_m y_n}
\\
&\quad-
(x_{im}y_{jl}-2)
\left[(x_{ik}y_{jn}-1)(x_{ik}y_{l n}-1)+1\right]
e^{x_i y_j+x_k y_n+x_m y_l}
\\
&\quad+
\left[-x_{ik}x_{im}y_{jl}^{2}+2x_{km}y_{jl}+4\right]
e^{x_i y_n+x_k y_l+x_m y_j}
\\
&\quad-
(x_{im}y_{jl}+2)
\left[(x_{ik}y_{jn}-1)(x_{ik}y_{l n}-1)+1\right]
e^{x_i y_l+x_k y_n+x_m y_j}
\\
&\quad+
\left[x_{ik}x_{im}y_{jl}^{2}+2x_{km}y_{jl}-4\right]
e^{x_i y_n+x_k y_j+x_m y_l}
\Bigr\}.
\end{aligned}
\end{equation}

\emph{Same column}
\begin{equation}
\begin{aligned}
&\left\langle |U_{ij}|^2|U_{kj}|^2\right\rangle
\\
&=
\frac{2}{
x_{ik}^{3}x_{im}^{2}x_{km}^{2}
y_{jl}^{3}y_{jn}^{3}y_{l n}}
\Bigl\{
\\
&\quad
(x_{ik}y_{jl}-2)
\left[(x_{im}y_{jn}-1)(x_{km}y_{jn}-1)+1\right]
e^{x_i y_j+x_k y_l+x_m y_n}
\\
&\quad+
(x_{ik}y_{jl}+2)
\left[(x_{im}y_{jn}-1)(x_{km}y_{jn}-1)+1\right]
e^{x_i y_l+x_k y_j+x_m y_n}
\\
&\quad-
(x_{ik}y_{jn}-2)
\left[(x_{im}y_{jl}-1)(x_{km}y_{jl}-1)+1\right]
e^{x_i y_j+x_k y_n+x_m y_l}
\\
&\quad+
\left[-x_{ik}^{2}y_{jl}y_{jn}+2x_{ik}y_{l n}+4\right]
e^{x_i y_n+x_k y_l+x_m y_j}
\\
&\quad+
\left[x_{ik}^{2}y_{jl}y_{jn}+2x_{ik}y_{l n}-4\right]
e^{x_i y_l+x_k y_n+x_m y_j}
\\
&\quad-
(x_{ik}y_{jn}+2)
\left[(x_{im}y_{jl}-1)(x_{km}y_{jl}-1)+1\right]
e^{x_i y_n+x_k y_j+x_m y_l}
\Bigr\}.
\end{aligned}
\end{equation}

\emph{Same entry}
\begin{equation}
\begin{aligned}
&\left\langle |U_{ij}|^4\right\rangle
\\
&=
\frac{2}{
x_{ik}^{3}x_{im}^{3}x_{km}
y_{jl}^{3}y_{jn}^{3}y_{l n}^{2}}
\Biggl\{
\\
&\quad
\Bigl[
x_{ik}x_{im}y_{jl}y_{jn}y_{l n}
(x_{ik}y_{jl}-1)(x_{im}y_{jn}-1)
\\
&\qquad
-y_{jn}(x_{ik}y_{jl}-2)
\bigl((x_{im}y_{jn}-1)(x_{im}y_{l n}-1)+1\bigr)
\\
&\qquad
-y_{jl}(x_{im}y_{jn}-2)
\bigl((x_{ik}y_{jl}-1)(x_{ik}y_{l n}+1)-1\bigr)
\Bigr]e^{x_i y_j+x_k y_l+x_m y_n}
\\[1mm]
&\quad+
\Bigl[
x_{ik}x_{im}y_{jl}y_{jn}y_{l n}(x_{im}y_{jn}-1)
\\
&\qquad
-y_{jn}(x_{ik}y_{jl}+2)
\bigl((x_{im}y_{jn}-1)(x_{im}y_{l n}-1)+1\bigr)
\\
&\qquad
-y_{jl}\bigl(x_{ik}x_{im}y_{jn}^{2}+2x_{km}y_{jn}-4\bigr)
\Bigr]e^{x_i y_l+x_k y_j+x_m y_n}
\\[1mm]
&\quad+
\Bigl[
-x_{ik}x_{im}y_{jl}y_{jn}y_{l n}
(x_{ik}y_{jn}-1)(x_{im}y_{jl}-1)
\\
&\qquad
+y_{jn}(x_{im}y_{jl}-2)
\bigl((x_{ik}y_{jn}-1)(x_{ik}y_{l n}-1)+1\bigr)
\\
&\qquad
+y_{jl}(x_{ik}y_{jn}-2)
\bigl((x_{im}y_{jl}-1)(x_{im}y_{l n}+1)-1\bigr)
\Bigr]e^{x_i y_j+x_k y_n+x_m y_l}
\\[1mm]
&\quad+
\Bigl[
x_{ik}x_{im}y_{jl}y_{jn}y_{l n}(x_{ik}y_{jl}-1)
\\
&\qquad
+y_{jn}\bigl(x_{ik}x_{im}y_{jl}^{2}-2x_{km}y_{jl}-4\bigr)
\\
&\qquad
-y_{jl}(x_{im}y_{jn}+2)
\bigl((x_{ik}y_{jl}-1)(x_{ik}y_{l n}+1)-1\bigr)
\Bigr]e^{x_i y_n+x_k y_l+x_m y_j}
\\[1mm]
&\quad+
\Bigl[
-x_{ik}x_{im}y_{jl}y_{jn}y_{l n}(x_{ik}y_{jn}-1)
\\
&\qquad
+y_{jn}(x_{im}y_{jl}+2)
\bigl((x_{ik}y_{jn}-1)(x_{ik}y_{l n}-1)+1\bigr)
\\
&\qquad
+y_{jl}\bigl(x_{ik}x_{im}y_{jn}^{2}-2x_{km}y_{jn}-4\bigr)
\Bigr]e^{x_i y_l+x_k y_n+x_m y_j}
\\[1mm]
&\quad+
\Bigl[
-x_{ik}x_{im}y_{jl}y_{jn}y_{l n}(x_{im}y_{jl}-1)
\\
&\qquad
-y_{jn}\bigl(x_{ik}x_{im}y_{jl}^{2}+2x_{km}y_{jl}-4\bigr)
\\
&\qquad
+y_{jl}(x_{ik}y_{jn}+2)
\bigl((x_{im}y_{jl}-1)(x_{im}y_{l n}+1)-1\bigr)
\Bigr]e^{x_i y_n+x_k y_j+x_m y_l}
\Biggr\}.
\end{aligned}
\end{equation}
\end{itemize}

\section{Conclusions}
\label{sec:c}
In this paper, we have demonstrated the usefulness of the Dunkl kernel \(K(\mathbf{x},\mathbf{y})\) in describing the Itzykson-Zuber model. Both the partition function and higher-order correlators admit remarkably simple expressions in terms of this kernel. The resulting formulation provides a unified framework for investigating this essentially non-Gaussian model and reveals a natural connection between unitary correlators and non-symmetric functions.

Our main technical results are:
\begin{itemize}
\item the non-symmetric analogue of the character expansion for Itzykson-Zuber correlators in terms of the Dunkl kernel, together with a procedure for computing correlators of arbitrary order (see eqs. (\ref{eq:c}), (\ref{eq:ke}), (\ref{eq:aii}), and (\ref{eq:wiii}));
\item the explicit expression for the Dunkl kernel in \( \beta = 1 \) case (see eq. (\ref{eq:kexp}));
\item the Ward identities for the generating functions of Itzykson-Zuber correlators (see eq. (\ref{eq:wiii})).
\end{itemize}

Potential directions of further research include:
\begin{itemize}
\item \( \beta \)- and \( (q,t) \)-deformations of the proposed construction;
\item the formulation of a non-Gaussian analogue of Wick's theorem within this framework;
\item a more direct connection with the existing determinantal formulae and a better understanding of the equivalence between the two formulations.
\end{itemize}
\begin{appendices}
\section{Determinantal formulae for correlators}
\label{sec:dffc}
This appendix contains well-known results about Itzykson-Zuber correlators --- their determinant(-like) formulae. Expressions for four-point correlators are made explicit here, so it is easier to compare them with ones in terms of Dunkl kernels (\ref{eq:c2})-(\ref{eq:cn}).

Motivated by the formula for pair correlator \autocite{MOR92a,Eyn04a}
\begin{equation}
C^{(1)}_{ij} = \left\langle |U_{ij}|^2 \right\rangle = \frac{(-1)^{i+j}e^{x_i y_j}\displaystyle\prod_{k=1}^{N-1}k!}
{\Delta(\mathbf x)\Delta(\mathbf y)}
\det_{\substack{k\ne i\\l\ne j}}
\left[
e^{x_k y_l}
-
\frac{
e^{x_k y_l}-e^{x_k y_j+x_i y_l-x_i y_j}
}{
(x_i-x_k)(y_j-y_l)
}
\right]
\end{equation}
Eynard and Prats Ferrer \autocite{EF06} proposed the following expression for the generating functions of higher order correlators
\begin{equation}
\label{eq:wcal}
\begin{split}
\MoveEqLeft \mathcal{W}_{\sigma}(\mathbf{u},\mathbf{v})\\
 &=\left<  \prod_{c \in \operatorname{cycles}(\sigma)}^{}\left[  \operatorname{tr} \left( \prod_{i \in c}^{} \frac{1}{u_i - X}U \frac{1}{v_i - Y}U^{-1} \right)  -\delta_{|c|,1} \right] \right>\\
&= \frac{(-1)^{n(N-1)}\displaystyle\prod_{k=1}^{N-1}k!}
{\Delta(\mathbf x)\Delta(\mathbf y)}
\sum_{\pi\in S_N}
\operatorname{sgn}(\pi)\,
e^{\sum_{r=1}^{N}x_r y_{\pi(r)}}
\left[
\prod_{r=1}^{N}
 M(x_r,y_{\pi(r)})
\right]_{\operatorname{id},\sigma}.
\end{split}
\end{equation}
where the \(n!\times n!\) transfer matrix is
\begin{equation}
 M(x,y)_{\rho,\tau}
=
\prod_{k=1}^{n}
\left[
\frac{1}{(u_k-x)(v_{\rho(k)}-y)} - \delta_{\rho(k),\tau(k)}
\right],
\qquad \rho,\tau\in S_n.
\end{equation}
Individual correlators are then obtained from this formula by taking the corresponding residues
\begin{equation}
C_{\mathbf{i}\mathbf{j}}^{\sigma} =\left(  \prod_{k = 1}^{n}\underset{\substack{u_k=x_{i_k}\\v_k=y_{j_k}}}
{\operatorname{Res}} \right)
 \mathcal{W}_\sigma(\mathbf u,\mathbf v).
\end{equation}
Clearing the denominator of each transfer matrix gives
\begin{equation}
 M(x_r,y_{\pi(r)})_{\rho,\tau}
=
\frac{
\displaystyle\prod_{k=1}^{n}
\left[
1-\delta_{\rho(k),\tau(k)}
(u_k-x_r)(v_{\rho(k)}-y_{\pi(r)})
\right]
}{
\displaystyle\prod_{k=1}^{n}(u_k-x_r)(v_k-y_{\pi(r)})}.
\end{equation}
The denominator is independent of \(\rho,\tau\). Consequently the complete matrix product has common denominator
\begin{equation}
\prod_{k=1}^{n}\prod_{r=1}^{N}(u_k-x_r)
\prod_{k=1}^{n}\prod_{s=1}^{N}(v_k-y_s).
\end{equation}
Taking residues evaluates its polynomial numerator at
\(u_k=x_{i_k},\,v_k=y_{j_k}\) and replaces this denominator by
\begin{equation}
\prod_{k=1}^{n}
\left[
\prod_{a\ne i_k}(x_{i_k}-x_a)
\prod_{b\ne j_k}(y_{j_k}-y_b)
\right].
\end{equation}
Thus,
\begin{equation}
C^\sigma_{\mathbf i\mathbf j}
=
\frac{
(-1)^{n(N-1)}\displaystyle\left( \prod_{k=1}^{N-1}k! \right)
\sum_{\pi\in S_N}
\operatorname{sgn}(\pi)\,
e^{\sum_{r=1}^{N}x_r y_{\pi(r)}}
\left[
\prod_{r=1}^{N}
L_r^{(\pi)}
\right]_{\operatorname{id},\sigma}}{
\displaystyle
\Delta(\mathbf x)\Delta(\mathbf y)
\prod_{k=1}^{n}
\left[
\prod_{a\ne i_k}(x_{i_k}-x_a)
\prod_{b\ne j_k}(y_{j_k}-y_b)
\right]
},
\end{equation}
where
\begin{equation}
\bigl(L_r^{(\pi)}\bigr)_{\rho,\tau}
=
\prod_{k=1}^{n}
\left[
1-
\delta_{\rho(k),\tau(k)}
(x_{i_k}-x_r)
(y_{j_{\rho(k)}}-y_{\pi(r)})
\right].
\end{equation}
For the two-point correlator, this gives
\begin{multline}
\left\langle |U_{ij}|^2\right\rangle
=
\frac{(-1)^{N-1}\displaystyle\prod_{m=1}^{N-1}m!}
{\displaystyle
\Delta(\mathbf x)\Delta(\mathbf y)
\prod_{a\ne i}(x_i-x_a)
\prod_{b\ne j}(y_j-y_b)}
\\\times
\sum_{\pi\in S_N}\operatorname{sgn}(\pi)\,
e^{\sum_r x_r y_{\pi(r)}}
\prod_{r=1}^{N}
\left[1-(x_i-x_r)(y_j-y_{\pi(r)})\right],
\end{multline}
which reduces to the determinant pair correlator formula (\ref{eq:pc}) after some simplifications.

In the four-point case with \(x_{ij} = x_i - x_j\) and \(y_{ij} = y_i - y_j\) the polynomial transfer matrix is
\begin{equation}
L_r^{(\pi)}
=
\begin{pmatrix}
(1-x_{ir}y_{j,\pi(r)})(1-x_{kr}y_{l,\pi(r)}) & 1\\[1mm]
1 & (1-x_{ir}y_{l,\pi(r)})(1-x_{kr}y_{j,\pi(r)})
\end{pmatrix}.
\end{equation}
And
\begin{align}
\label{eq:eyn4}
\left\langle |U_{ij}|^2|U_{kl}|^2\right\rangle&=
\frac{\displaystyle\left( \prod_{m=1}^{N-1}m! \right) \sum_{\pi\in S_N}
\operatorname{sgn}(\pi)\,
e^{\sum_{r=1}^{N}x_r y_{\pi(r)}}
\left[
\prod_{r=1}^{N}
L_r^{(\pi)}
\right]_{11}}
{\displaystyle
\Delta(\mathbf x)\Delta(\mathbf y)
\prod_{a\ne i}x_{ia}
\prod_{a\ne k}x_{ka}
\prod_{b\ne j}y_{jb}
\prod_{b\ne l}y_{lb}}.\\
\left\langle U_{ij}U_{kl}\overline{U_{il}}\overline{U_{kj}}\right\rangle &=
\frac{\displaystyle\left( \prod_{m=1}^{N-1}m! \right) \sum_{\pi\in S_N}
\operatorname{sgn}(\pi)\,
e^{\sum_{r=1}^{N}x_r y_{\pi(r)}}
\left[
\prod_{r=1}^{N}
L_r^{(\pi)}
\right]_{12}}
{\displaystyle
\Delta(\mathbf x)\Delta(\mathbf y)
\prod_{a\ne i}x_{ia}
\prod_{a\ne k}x_{ka}
\prod_{b\ne j}y_{jb}
\prod_{b\ne l}y_{lb}}.
\end{align}
\end{appendices}
\section*{Acknowledgements}
We gratefully acknowledge support from the Ministry of Science and
Higher Education of the Russian Federation (agreement
no. 075-03-2025-662).
\section*{AI disclosure statement}
ChatGPT (GPT-6.2) was used to assist with selected derivations, bibliography preparation, and linguistic editing. All output was verified by the authors.
\printbibliography
\end{document}